\documentclass[10pt,twocolumn,letterpaper]{article}

\usepackage[pagenumbers]{cvpr} 

\definecolor{cvprblue}{rgb}{0.21,0.49,0.74}
\usepackage[pagebackref,breaklinks,colorlinks,allcolors=cvprblue]{hyperref}

\usepackage{multirow}

\def\confName{CVPR}
\def\confYear{2027}

\title{Controllable Fluid Motion Synthesis with Video Diffusion Model}

\author{
Hao Jin$^{1}$ \quad Hengyuan Chang$^{1}$ \quad
Zhengyang Wang$^{1}$ \quad Shaojun Hu$^{2}$ \quad
Haoran Xie$^{1,3}$\thanks{Corresponding author.}\\
$^{1}$Japan Advanced Institute of Science and Technology\\
$^{2}$Northwest A\&F University\\
$^{3}$Waseda University
}

\begin{document}
\maketitle

\begin{abstract}
Animating fluid elements in landscape images can break the boundaries of static art, bringing scenes to life and immersing viewers in a dynamically evolving natural environment. However, fluid motions are complex and exhibit diverse flow patterns, which present significant challenges for fluid video generation and editing. To address these challenges, we propose SketchFluid, a novel framework that generates naturally flowing fluid motions from motion sketches and text prompts that explicitly control fluid motions through intuitive sketch control. The proposed framework begins with a conditional text-to-image diffusion model for generating an initial motion field of fluid from input sketches with text prompts. Subsequently, we introduce a temporal motion prediction network that predicts the evolution of fluid dynamics over time, either from the generated initial motion field or between given start and end states, thereby producing a coherent temporal motion sequence that captures intricate fluid dynamics. Finally, the predicted temporal motion sequence is used to guide the diffusion transformer (DiT)-based image-to-video diffusion model, enabling the generation of fluid videos with natural dynamics and user control. We verified that the proposed framework can effectively synthesize fluid videos with the controlled fluid motions from intuitive sketch inputs, achieving high-quality and controllable fluid motion generation in both naturalistic and stylized landscape scenes. We also showcase the advantages of SketchFluid through qualitative and quantitative comparisons against state-of-the-art controllable image-to-video generation approaches.
\end{abstract}

\begin{figure*}
\centering
  \includegraphics[width=\linewidth]{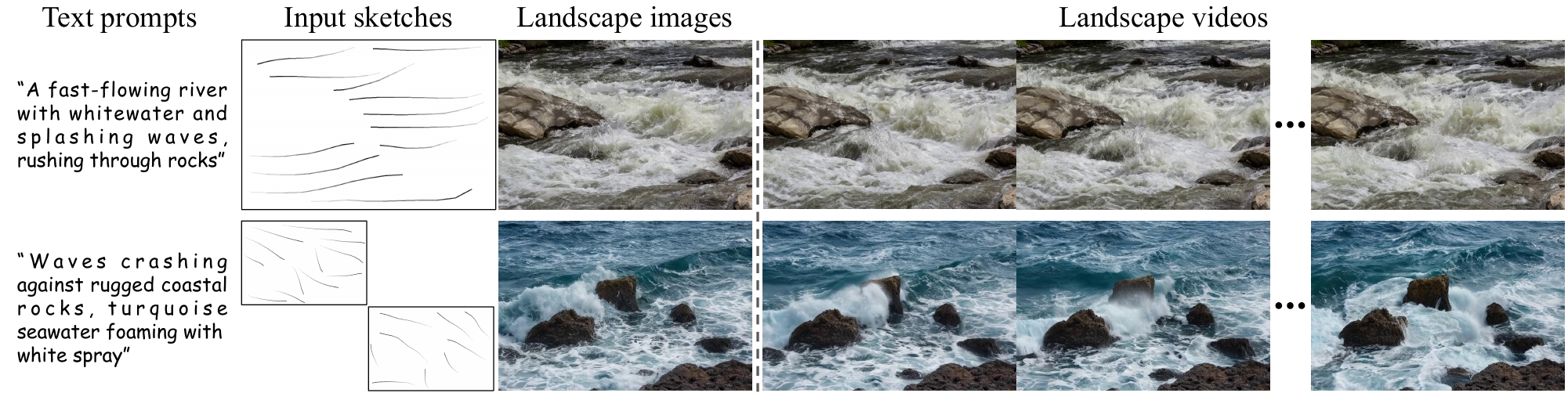}
  \caption{SketchFluid is capable of animating fluid elements in static landscape images, achieving natural fluid dynamics under the guidance of motion sketches and text prompts. The directional information in the sketches is intuitively conveyed through white-to-black gradient lines. Highly recommend viewing the video results in the supplementary video.}
  \label{fig:teaser}
\end{figure*}

\section{Introduction}

Fluid motions play an important role in visual contents with growing attention for their broad applications in computer graphics and vision, virtual reality (VR) fields. As an intricate and appealing visual representation, fluid motions not only offer a rich aesthetic experience but also enhance the environmental atmosphere and emotional expression in visual content. The fluid animation production typically depends on either physics-based simulations or manual 3D environment construction, which are both labor-intensive and time-consuming. It is challenging to efficiently generate fluid motions that align with human intent while requiring intuitive interaction and maintaining both aesthetic quality and temporal consistency. To solve this issue, this work aims to provide sketch-guided fluid motion generation, where sketches serve as intuitive control signals for specifying flow directions and local motion structures.

Motivated by the temporal stability observed in simple real-world fluid motion, previous works tried to generate landscape cinemagraphs \cite{holynski2021animating,mahapatra2022controllable,mahapatra2023text,jin2026sketch}. However, cinemagraphs have difficulty capturing complex motions because the frames are generated from a single static motion field. Recently, diffusion models achieved outstanding performance in high-quality image generation \cite{rombach2022high} and video generation \cite{he2022latent}. It is promising to adopt text/image-to-video diffusion models to construct a user-friendly and automated pipeline for fluid motion video generation without complex physical modeling, but the generated results often exhibit unrealistic fluid motions with limited controllability over their dynamics. Current controllable video generation methods \cite{wang2024motionctrl, zhang2025tora} mainly focus on the trajectory control of single solid objects, with insufficient attention paid to the complex and continuous fluid motions. 

To address these challenges, we introduce SketchFluid, a sketch-guided framework for fluid motion generation in static images using controllable video diffusion models. The proposed framework consists of three steps: sketch-guided motion field generation, temporal motion field prediction, and motion-guided fluid video generation. We first generate a motion field from user-provided motion sketches and apply the extracted mask to it. Subsequently, we adopt a temporal motion prediction network to predict the subsequent motions along the temporal axis based on the generated initial motion field, ensuring motion continuity and visual naturalness. This network can also interpolate motions between two generated transient motion fields, producing smooth and physically plausible transitional dynamics. Finally, we propose a motion-guided video generation model that enables the fluid elements in the synthesized landscape video to both align with user input sketches and exhibit realistic motion movements, as shown in Figure \ref{fig:teaser}. In summary, our contributions are as follows:
\begin{itemize}
\item We propose a novel framework that enables the generation of realistic fluid motion in still landscape images, guided seamlessly by motion sketches.

\item We introduce a temporal motion prediction network to forecast coherent motion sequences from the generated initial motion field of fluid elements or interpolate smooth transitional motion between two transient fluid motions. This approach enhances the flexibility and realism of fluid motion while maintaining sketch-based guidance.

\item We leverage a DiT-based motion-guided video diffusion model to achieve precise control of water flow motion through the predicted motion sequences. By validating SketchFluid against state-of-the-art methods, we demonstrate that our approach can generate fluid motions in more realistic and flexible styles.

\end{itemize} 

\section{Related Work}

\subsection{Fluid Motion Synthesis}
Animating fluid motions in still images is an interesting and challenging topic in computer vision and graphics communities \cite{ lockyer2012amotion, kazi2014draco, prashnani2017phase}. The earliest methods \cite{chuang2005animating} adopted stochastic motion textures to represent complex motions. With the advancement in deep learning, neural networks were leveraged to directly estimate the fluid motion fields \cite{endo2019animating, xue2021learning}. Holynski et al. \cite{holynski2021animating} employed an image-to-motion network to generate a single motion field for producing animated looping cinemagraphs. StyleCineGAN \cite{choi2024stylecinegan} used a pre-trained StyleGAN to synthesize high-quality landscape cinemagraph warped by the predicted motion field. The physical simulations are also used to obtain more accurate and visually plausible motion fields of fluid flow, such as surface-based fluid simulation \cite{fan2023simulating}. ANFluid \cite{zhai2024anfluid} integrates physics-aware simulation (PAS) with dual-flow texture learning (DFTL) to effectively animate natural fluid images. Jia et al. \cite{jia2025learning} predicted fluid motion using a physics-informed neural network that integrates data priors with physical laws, producing fluid animations that are both realistic and physically consistent. To control the fluid motion generation, the hint-based  \cite{mahapatra2022controllable} and text-guided methods \cite{mahapatra2023text} were proposed to control the fluid direction in the generated frames. Xie et al.~\cite{xie2024dualsmoke} proposed DualSmoke, which generates Lagrangian coherent structures from hand-drawn sketches and derives detailed flow patterns to guide smoke simulation. Xie et al.~\cite{xie2024dynamic} employed differentiable rendering to reconstruct ocean geometry and wave dynamics from video sequences. Inspired by the landscape cinemagraphs synthesis with motion sketches \cite{jin2026sketch}, SketchFluid generates controllable fluid videos from a single static image using sketch-derived temporal motion fields to guide video diffusion, without requiring fluid simulation or video-based reconstruction.

\subsection{Video Diffusion Models}
Recent advances in diffusion models have highlighted their
strength in generating photorealistic and high-quality visual
content \cite{rombach2022high, li2022srdiff, li2023gligen, mou2024t2i, wan2025wan, kong2024hunyuanvideo}. For adapting latent diffusion models (LDM) for video generation, 3D U-Net denoising network \cite{blattmann2023align} was used for LDM model and fine-tuned on encoded videos. AnimateDiff \cite{guo2023animatediff} enables existing personalized text-to-image (T2I) models to generate animations by integrating a pre-trained motion module. I2V-Adapter \cite{guo2024i2v} can maintain the identity of the input image by leveraging a cross-frame attention mechanism to propagate the clean image through noised frames. Recent video diffusion models adopted the DiT architecture as the denoising network for improved effectiveness \cite{yang2024cogvideox, ma2025latte}. One of the most impressive works is OpenAI's Sora \cite{openai2024sora}, which models spatio-temporal tokens in a unified latent space to capture long-term temporal dependencies, thereby generating temporally coherent and realistic long-duration videos. The Alibaba Group proposed Wan2.1 \cite{wan2025wan} for video generation, which is the first model that can generate visual text in both English and Chinese. Recent works injected physical information into video generation models to enhance the motion plausibility and physical consistency of the generated results \cite{liu2024physgen, xue2025phyt2v, xie2025physanimator}. Zheng and Huang~\cite{zheng2026photorealistic} proposed T2VFire, which integrates a multimodal large language model and fire-specific knowledge to generate keyframes and refine prompts for a pre-trained video diffusion model. While T2VFire guides video generation through domain knowledge and prompt refinement, SketchFluid uses temporally evolving dense motion fields predicted from user-provided sketches to explicitly control fluid motion. To improve the controllability of video generation, the control of camera motion \cite{wang2024motionctrl, zheng2024cami2v, zhou2025latent}, object trajectory \cite{yin2023dragnuwa, ma2024trailblazer, zhang2025tora}, optical flow \cite{shi2024motion, koroglu2025onlyflow}, hand-drawn sketches \cite{liu2025sketchvideo, jiang2025vidsketch, qu2025controllable} were proposed. In contrast to single object and scene control \cite{wang2024motionctrl, zhang2025tora}, this work focuses on the video generation of complex fluid motions using video diffusion models.

\begin{figure*}[t]
\centering
  \includegraphics[width=\linewidth]{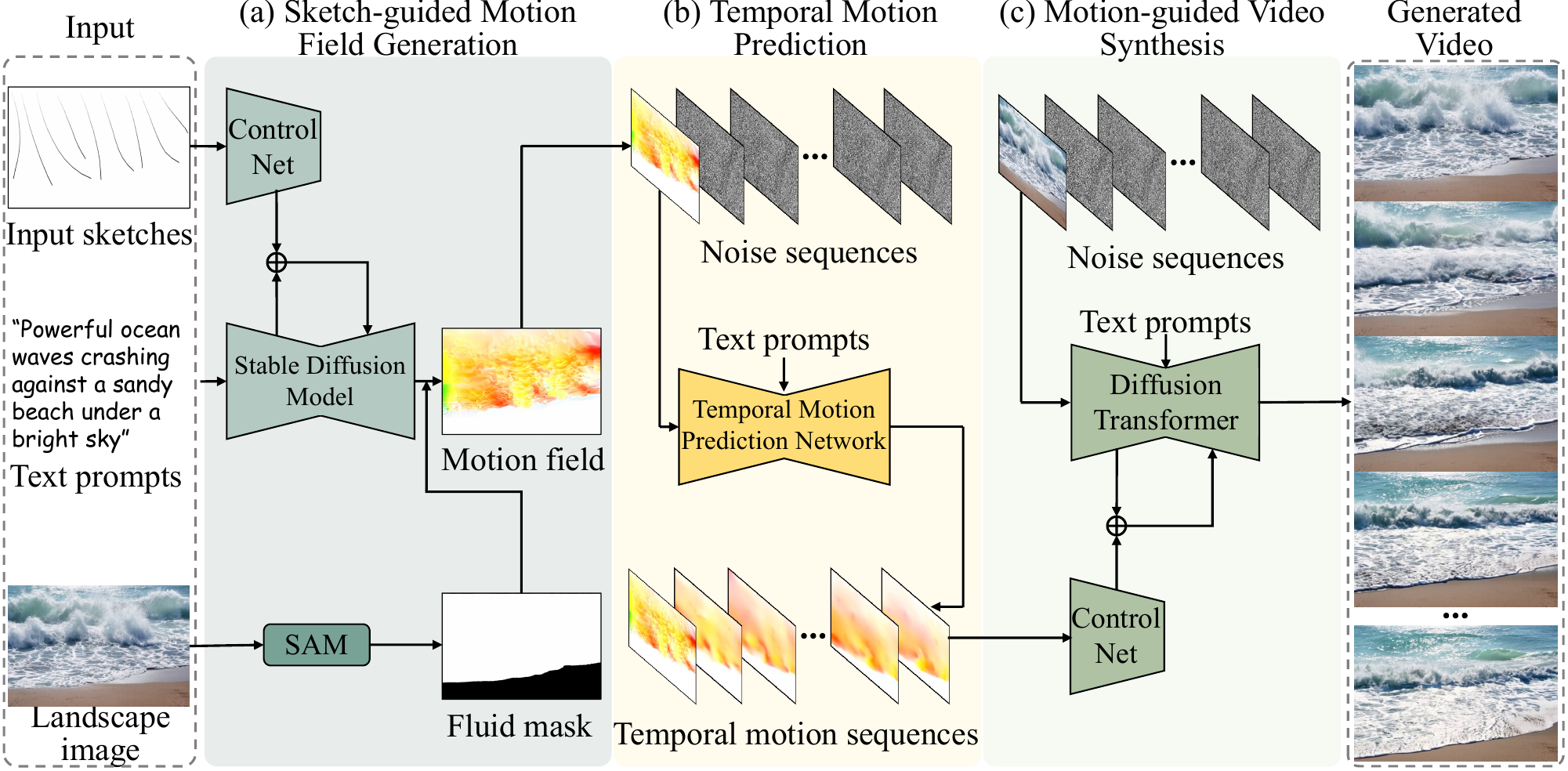}
  \caption{The workflow of SketchFluid. The proposed framework can generate fluid motion in still landscape images with (a) sketch-guided motion field generation, (b) temporal motion prediction, and (c) motion-guided video synthesis stages.}
  \label{fig:framework}
\end{figure*}

\section{Methods}
\subsection{Overview}
In this paper, we introduce a sketch-guided framework to synthesize the natural fluid motion in static landscape images. Figure \ref{fig:framework} illustrates the workflow of the proposed sketch-guided landscape video synthesis framework. Firstly, a single motion field is generated from the input motion sketches, with the motion constrained within a predefined fluid mask. Secondly, a temporal motion prediction network is trained to predict the progressive evolution of fluid motion across extended time steps. Finally, the fluid motion video is generated from the input still image based on the predicted temporal motion sequences.

\subsection{Preliminary: Latent Video Diffusion Model}
The Latent video diffusion model (LVDM) adapts the Latent Diffusion Model (LDM) \cite{rombach2022high} for image generation to video generation tasks by employing a 3D U-Net as the denoising network. A video $x=\{ I_0, I_1, ..., I_{N-1} \} $ is represented as a sequence of $N$ frames $I$. To improve training and inference efficiency, the video is encoded into a latent space using a variational autoencoder (VAE) $z=\mathcal{E}(x)$. In the forward diffusion process, the latent code $z_0$ is constructed as:
\begin{equation}
\label{eqn:latent}
z_t=\sqrt{\bar{\alpha}_t}z_0+\sqrt{1-\bar{\alpha}_t}\epsilon,
\end{equation}
where $\bar{\alpha}_t$ are diffusion scheduling constants \cite{ho2020denoising}, and $\epsilon \in \mathcal{N}(0,I)$ denotes Gaussian noise. A video is generated by progressively denoising a noisy input using a denoising 3D U-Net $\epsilon_{\theta}$ through a series of reverse diffusion steps. During training, the denoising 3D U-Net $\epsilon_{\theta}$ is trained to predict $z_t$ by minimizing an objective function:
\begin{equation}
\label{eqn:ldm_loss}
L_\epsilon=\|\epsilon-\epsilon_\theta(z_t;c,t)\|_2^2,
\end{equation}
where $c$ denotes the input condition embedding, such as text, images, and trajectories, $t$ denotes a timestep uniformly sampled from $1,...,T$, $T$ denotes the number of diffusion steps. The denoised latent is subsequently decoded into a video using the VAE decoder. Recently, Diffusion Transformers \cite{peebles2023scalable} have been used to replace U-Net in diffusion models with a Transformer architecture that can significantly improve the model’s expressiveness and scalability for video generation tasks \cite{ma2025latte, yang2024cogvideox}.

\subsection{Sketch-Guided Motion Field Generation}
\label{subsec:motion_field_predict}
Sketches offer a more intuitive and interactive means of user expression than text prompts or trajectories, allowing for greater flexibility in controlling content layout and motion patterns. We use sketches as control signals to guide the fluid motion generation in landscape scenes. Common sketches fail to provide directional information that can guide fluid motions. To solve this issue, we introduce a white-to-black gradient into the sketches to provide directional cues, enabling the model to learn vectorized motion representations. Note that these sketches differ fundamentally from trajectories, which represent the path curve traced by a single particle's motion observed at different time steps. In contrast, our sketches are analogous to streamlines, a collection of curves defined at a single time instant, whose tangent vectors jointly constitute the fluid’s motion field. These streamlines describe the instantaneous motion direction of fluid elements at every spatial location. Therefore, our sketches provide a more direct and spatially coherent representation of the dynamic structure of fluid motion. We employ ControlNet \cite{zhang2023adding} to generate an initial motion field from the motion sketches with text prompts. 
The generated motion field captures not only the local motion directions but also the spatial distribution of motion magnitude and variation patterns, thereby characterizing the transient dynamical behavior of the fluid. 

To train our ControlNet, we construct paired streamline– \ motion-field data. Streamlines are extracted directly from the ground-truth velocity fields. Given a 2D motion field:
\begin{equation}
\label{eqn:motion_field}
m(x,y)=(u(x,y), v(x,y)),
\end{equation}
where $u(x,y)$ and $v(x,y)$ denote the instantaneous horizontal and vertical velocity components at spatial position $(x,y)$, respectively. The function of streamlines is defined as follows:
\begin{equation}
\label{eqn:streamlines}
\frac{d\mathbf{x}}{ds}=v(\mathbf{x}(s)),
\end{equation}
where $\mathbf{x}(s)=(x(s),y(s))$ denotes the trajectory of a particle advected by the motion field. We initialize a set of seed points uniformly across the domain and numerically integrate the system forward and backward in time using a fourth-order Runge–Kutta method. This procedure yields smooth and spatially coherent streamline curves, which are used as sketches paired with the corresponding motion fields for ControlNet training.

In contrast to prior cinemagraph generation approaches \cite{mahapatra2022controllable, mahapatra2023text, jin2026sketch}, this work can generate a colored representation of the motion field. By reformulating motion field generation as an image generation task, this approach leads to substantial reductions in both training time and computational resource requirements. To avoid unintended motion artifacts in regions without sketch-based guidance, we employ Grounded-SAM \cite{ren2024grounded} to automatically extract fluid region masks from the target landscape images. Given a target image, fluid-related text prompts (e.g., ``water'', ``river'', ``waterfall'', ``sea'', ``lake'', and ``stream'') are first used by GroundingDINO \cite{liu2024grounding} to detect potential fluid regions. The detected bounding boxes are then fed into Segment Anything Model (SAM) \cite{kirillov2023segment} as spatial prompts to generate fine-grained segmentation masks. The resulting masks are filtered and merged to form the final fluid mask, which is applied to the generated motion field before temporal motion prediction. This automatic Grounded-SAM-based procedure can isolate fluid regions without requiring additional user interaction.

\subsection{Temporal Motion Prediction}
\begin{figure}[t]
\centering
  \includegraphics[width=\linewidth]{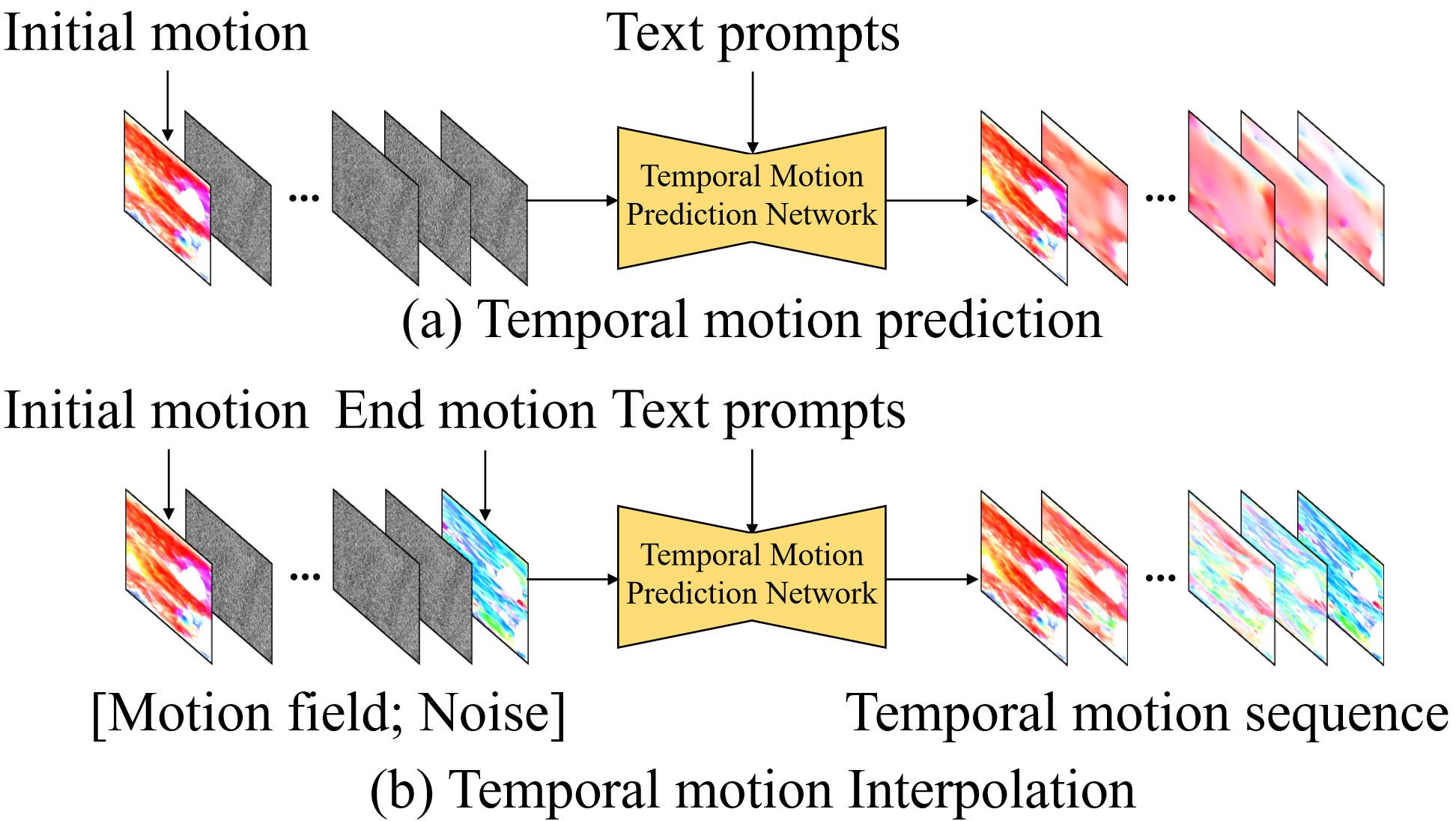}
  \caption{The temporal motion prediction network can either predict the subsequent fluid motion from an initial motion field or perform motion interpolation given both an initial motion field and an end (target) motion field.}
  \label{fig:motion_predict}
\end{figure}

Although a single motion field can partially approximate fluid motions \cite{holynski2021animating}, it may fail to capture complex dynamic behaviors beyond the Eulerian motion, such as the transient deformations caused by liquid collisions and the fine-grained details during the splashing and dissipation of waves. To solve these issues, we utilize DiT-based video diffusion models to directly predict the subsequent fluid motion, conditioned on the initial motion field and text prompts, which can effectively learn complex spatiotemporal dynamics from sequential data with long-range temporal dependencies. Furthermore, to enhance the controllability of fluid motion, the temporal motion prediction network supports interpolation between two motion fields generated from different sketches, enabling seamless blending and flexible control across distinct flow patterns, as shown in Fig. \ref{fig:motion_predict}(b).

Due to the limited number of temporal motion sequences compared to large-scale open-domain video datasets \cite{wang2023internvid} used for training video generation models, it is difficult to effectively transfer the model from video generation to temporal motion prediction using full training. Therefore, we adopt the Low-Rank Adaptation (LoRA) \cite{hu2022lora} approach as a domain adapter to fine-tune the pretrained DiT-based video generation model, by inserting the domain adapter into the cross-attention layers in the transformer. Specifically, for any weight matrix $W_0 \in R^{d \times k}$ in the pretrained model, LoRA introduces a learnable low-rank update defined as:
\begin{equation}
\label{eqn:lora}
W=W_0 + \Delta W, \Delta W=BA,
\end{equation}
where $A \in \mathbb{R}^{r \times k}$ and $B \in \mathbb{R}^{d \times r}$ are trainable matrices with a low rank $r \ll \min(d,k)$. During fine-tuning, the original weight $W_0$ is kept frozen and only the low-rank parameters $A$ and $B$ are optimized, enabling efficient domain adaptation with very few trainable parameters. We then optimize the parameters of the domain adapter on temporal motion sequences with the same objective function in Eq. \ref{eqn:ldm_loss}. The predicted results demonstrated that our temporal motion prediction model can generate the subsequent fluid motion based on its initial state.

\subsection{Motion-guided Video Synthesis}
We generate the fluid motion video with the given reference landscape image and the predicted temporal motion sequence. To incorporate the temporal motion sequence as a conditional signal, we leverage a ControlNet architecture \cite{zhang2023adding} to encode this motion information and inject it into the generation process. Specifically, this module performs downscaling and feature encoding, followed by temporal compression to extract a compact and informative motion representation. The resulting motion features are then fused with the hidden states of the main network via a zero-convolution mechanism, providing temporal guidance for the video generation process. The ControlNet copies the initial six transformer layers from the base architecture and fine-tunes them independently, while keeping the corresponding layers in the backbone network frozen. This design facilitates task-specific adaptation without compromising the integrity of the pretrained model. The training aims to minimize the following objective function:
\begin{equation}
\label{eqn:control}
L_\epsilon=\|\epsilon-\epsilon_\theta(z_t;{p,\mathcal{F}},t)\|_2^2,
\end{equation}
where $p$ and $\mathcal{F}$ denote the control signal text and the temporal motion sequence, respectively. 

\begin{figure*}[t]
\centering
  \includegraphics[width=\linewidth]{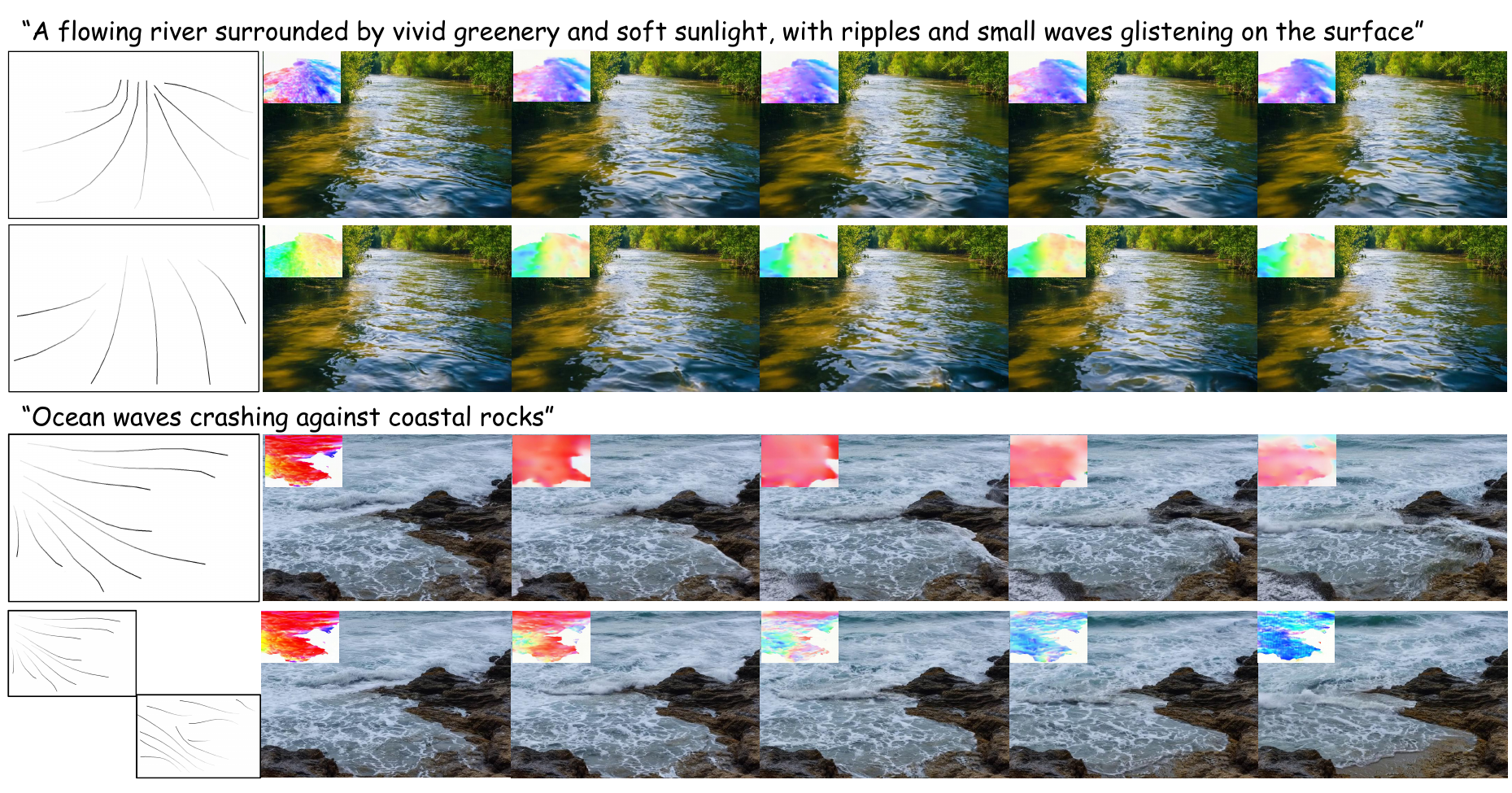}
  \caption{Landscape animation results with different motion sketches. By predicting temporal motion sequences from the dense motion field generated based on user-provided motion sketches, the resulting fluid is effectively guided to exhibit diverse flow directions and morphological features. The temporal motion sequences are also visualized. (In supplementary video 01:44-02:00).}
  \label{fig:diff_sketches}
\end{figure*}

\section{Implementation Details}

\subsection{Training Settings}
All modules in SketchFluid were trained with an Intel Xeon Gold 6442Y 2.60 GHz CPU and 4 NVIDIA Tesla H100 GPUs. The sketch-guided motion field generation network was trained with a batch size of 8 on a single GPU, using the Adam optimizer with a learning rate of $5\times10^{-6}$. For the temporal motion prediction network, we fine-tuned CogVideoX-5B-I2V model \cite{yang2024cogvideox} using LoRA with a rank of 128 and a LoRA alpha of 64. The learning rate was set to $1\times10^{-4}$, the batch size was 8, and the model was trained for 30,000 steps. For the motion-guided video generation model, we used a learning rate of $1\times10^{-4}$ and a batch size of 4, and trained the model for 12,000 steps. During inference, SketchFluid uses 50 denoising steps and a guidance scale of 6.0 to generate 49-frame videos at a resolution of $720\times480$, taking approximately 12 minutes per video on a single NVIDIA H100 GPU.

\subsection{Dataset and Preprocessing}
SketchFluid is trained on the existing Landscape dataset \cite{holynski2021animating}, which contains 4,912 video-caption pairs. In our experiments, 4,750 samples are used for training and 162 samples are used for validation. Each raw video clip contains 60 frames with a resolution of $720\times1280$. All videos are resized to $720\times480$, and 49 consecutive frames are sampled from each video clip as the model input during training to match the spatial and temporal characteristics of videos generated by CogVideoX. 

The text prompts used in our experiments were manually prepared with optional assistance using LLM-based linguistic refinement. We checked all prompts to ensure that they accurately describe the input scene and the target fluid type, such as rivers, waterfalls, ocean waves, and smoke. For all baseline comparisons, the same reference images and text prompts were used to ensure consistent input conditions.

To avoid the inaccuracy and heavy labor associated with manual annotations, the guiding motion sketches for fluid motion in this study are generated by extracting streamlines from the provided 2D motion field data, similar to the approach proposed in Jin et al. \cite{jin2026sketch}. Streamlines show the instantaneous paths of fluid particles, effectively capturing the structure of complex motion fields. In this work, we employ the commonly used Runge-Kutta method \cite{press2007numerical} to compute the streamlines. To facilitate the learning of motion features, we resample each streamline into 20 uniformly spaced points and apply a continuous color gradient from white to black for representation. During training, the motion sketches are collected by extracting streamline-like curves from ground-truth 2D motion fields to build paired sketch--motion supervision. At inference time, the model takes motion sketches as control inputs and does not require ground-truth motion fields or videos. The visualization technique for the colored representation of the motion field is based on the method developed by Baker et al. \cite{baker2011database}. 

\begin{figure}[t]
\centering
  \includegraphics[width=\linewidth]{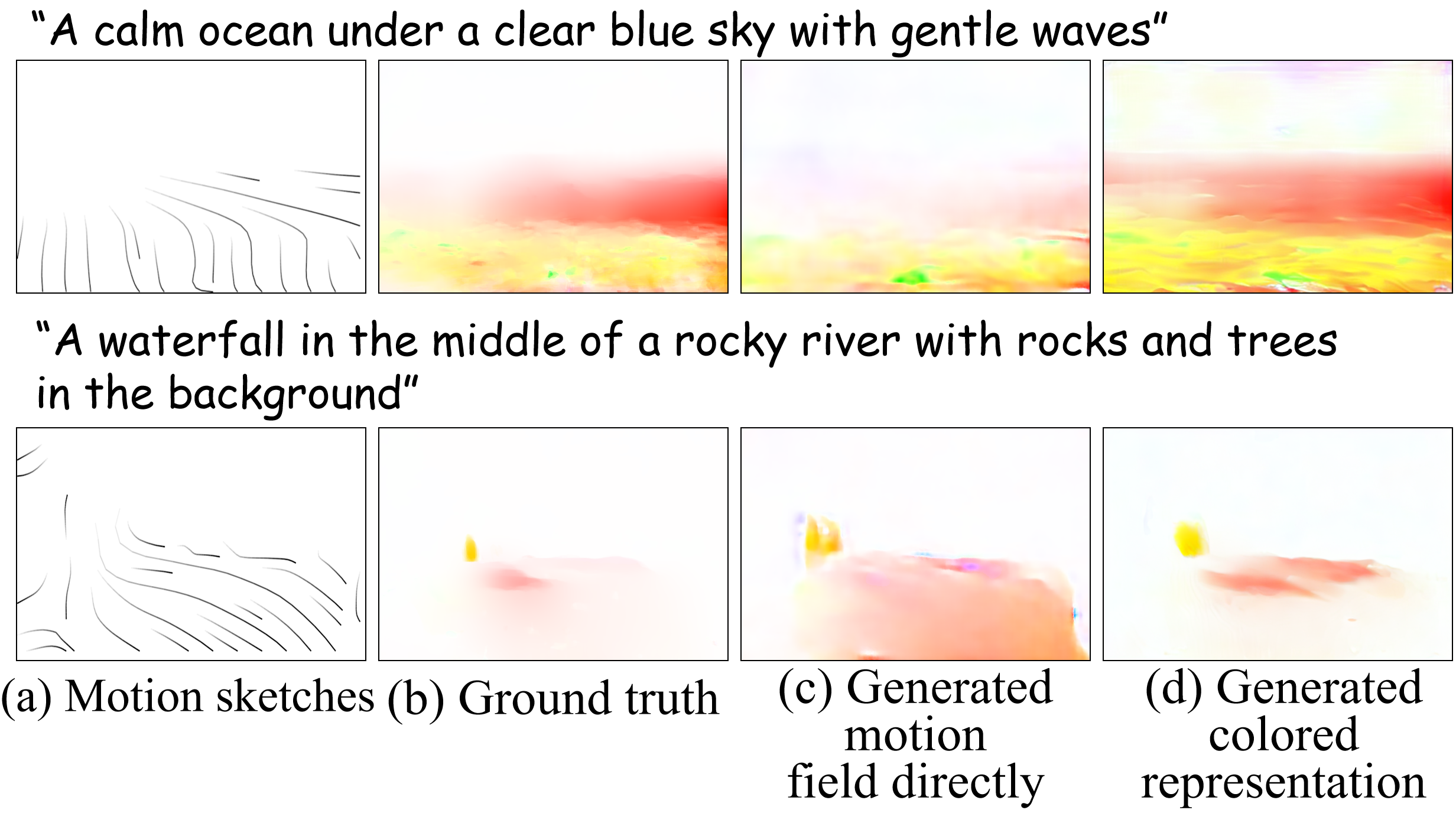}
  \caption{Comparison between the generated motion fields and their colored representation. The generated colored representation retained more details.}
  \label{fig:motion}
\end{figure}

\begin{figure*}[t]
\centering
  \includegraphics[width=\linewidth]{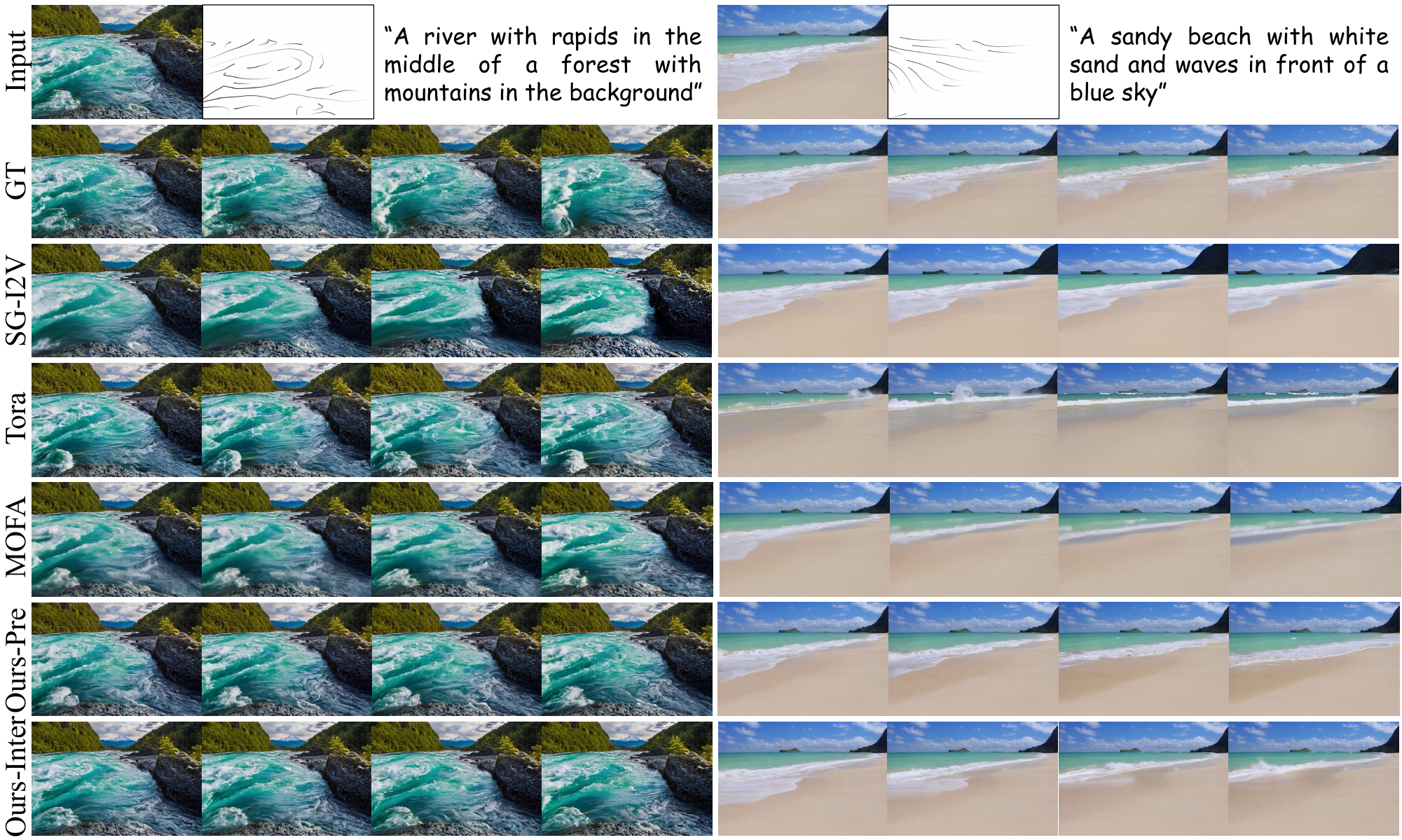}
  \caption{Qualitative Comparison. We compare our generated landscape video results against Tora, SG-I2V and MOFA-Video. The input motion sketches are extracted from ground-truth motion fields, and the corresponding trajectories for Tora, SG-I2V, and MOFA-Video are converted from these sketches. It can be observed that our generated results are close to the ground truth (GT). (In supplementary video 02:32-03:04).}
  \label{fig:quality_compare}
\end{figure*}

The temporal motion sequences are extracted from videos in the landscape dataset as ground-truth supervision using VideoFlow \cite{shi2023videoflow}, a state-of-the-art method for dense motion field estimation across multiple video frames. Specifically, for each frame $I_n$ in the target video, we extract a local window of $5$ consecutive frames $[I_{n-2}, I_{n-1}, I_{n}, I_{n+1}, I_{n+2}]$. This sequence is fed into the VideoFlow $\mathcal{T}$ to generate the corresponding motion fields:
\begin{equation}
\{ F_{t \rightarrow t+1} \}_{t = n-2}^{n+1} = \mathcal{T}\left( \{ I_t \}_{t = n-2}^{n+2} \right)
\end{equation}
where $F_{t \rightarrow t+1}$ represents the motion between frames $t$ and $t+1$. The estimated motion fields are then averaged along the temporal dimension to obtain a representative motion field for each frame window, which helps reduce noise and temporal fluctuations, thereby improving temporal consistency and robustness against transient estimation errors. These per-window motion fields are then stacked over time to construct the temporal motion sequence:
\begin{equation}
\mathcal{F}=\{\, \bar{F}_k = \frac{1}{4} \sum_{t = k-2}^{k+1} F_{t \rightarrow t+1} \,\}_{k = n}^{n+T}
\end{equation}
where each \( \bar{F}_k \) represents the average of four consecutive optical flows centered around frame \( I_k \). The resulting temporal motion sequence is 4 frames shorter than the original video sequence due to the windowing operation (2 frames missing at both ends). We recover the missing frames using linear interpolation. This approach helps maintain temporal continuity and minimizes artifacts caused by the absence of motion information at the sequence boundaries.

\subsection{Baseline Settings}

For the baselines, we used the official implementations of Tora~\cite{zhang2025tora}, SG-I2V~\cite{namekata2024sgi2v}, and MOFA-Video~\cite{niu2024mofa}. To ensure a fair comparison, all methods were provided with the same reference images, text prompts, and motion-control inputs converted from the same motion sketches. Since different models have their own default or recommended video lengths and output resolutions, we preserved their official inference configurations and only adjusted the necessary settings for compatibility with our input conditions. Specifically, Tora generates videos with a resolution of $720\times480$ and 49 frames, SG-I2V generates videos with a resolution of $1024\times576$ and 14 frames, and MOFA-Video generates videos with a resolution of $768\times512$ and 25 frames.

Since Tora, SG-I2V, and MOFA-Video use sparse trajectories as control inputs, we convert each motion sketch into ordered trajectory curves following the white-to-black gradient direction. Each curve is resampled into 20 points, with coordinates scaled to the corresponding baseline's input resolution. For Tora and MOFA-Video, we follow their official implementations, which employ piecewise-linear interpolation and piecewise cubic Hermite interpolation (PCHIP) to obtain 49 and 25 frame-wise trajectory positions, respectively. For SG-I2V, we adapt the sketch trajectories to its 14-frame sequence using linear interpolation. Each trajectory is initialized with a zero-size bounding box that moves along the trajectory, with a minimum control region of one cell on the guidance feature grid. For consistent evaluation, we additionally standardize the generated videos to a resolution of 720 × 480 and 49 frames using spatial resizing and pixel-wise linear temporal interpolation. This post-processing is applied after video generation and does not modify the original inference procedures of the baseline methods.

\begin{figure*}[t]
\centering
  \includegraphics[width=\linewidth]{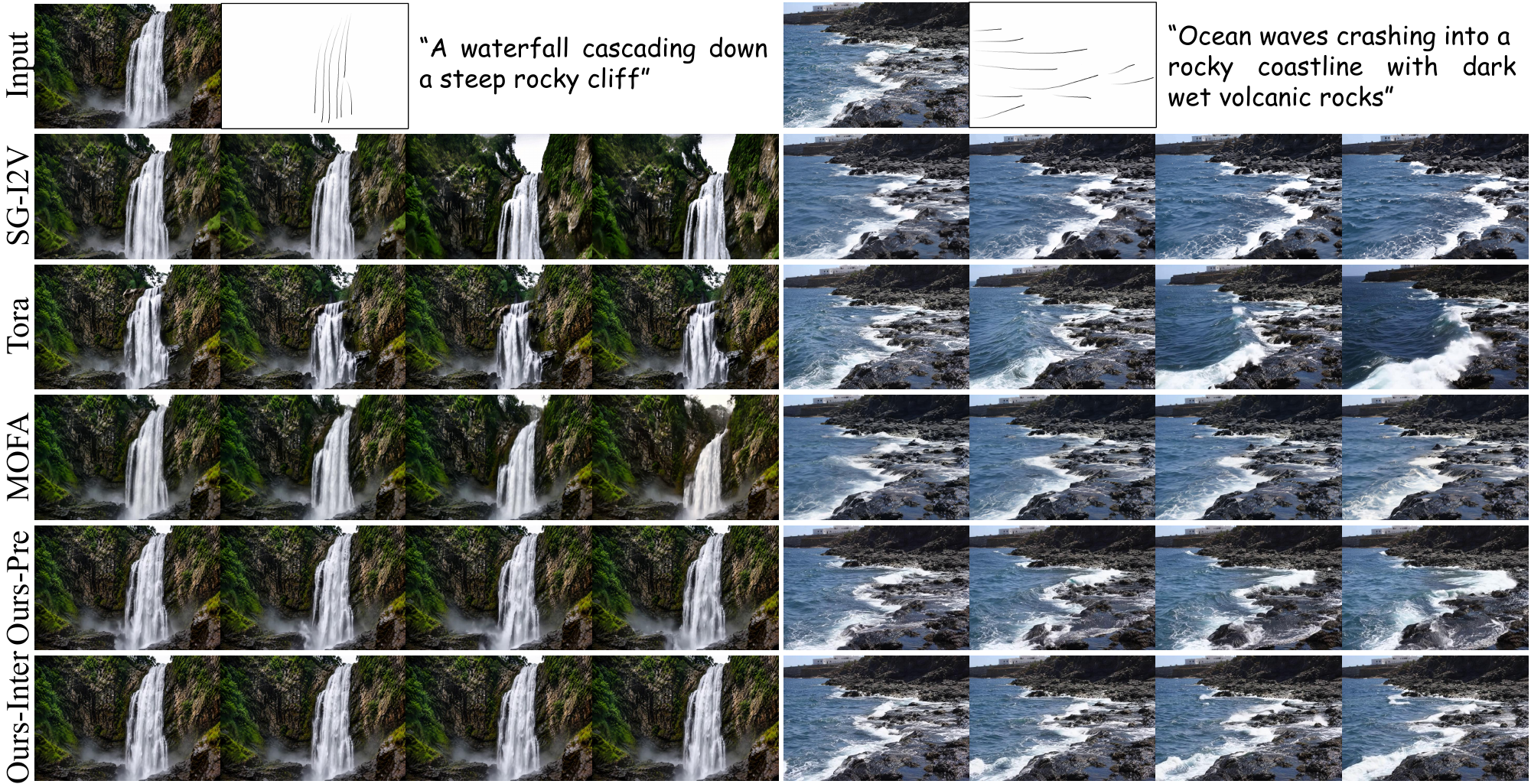}
  \caption{Qualitative comparison using hand-drawn motion sketches. These sketches are not derived from ground-truth motion fields and are only used as inference-time control inputs. We compare our generated landscape video results with Tora, SG-I2V, and MOFA-Video. For Tora and SG-I2V, the trajectory inputs are converted from the same motion sketches used by our method. The results show that SketchFluid better follows the specified motion sketches and preserves spatially continuous fluid motion patterns. (For more details, please refer to the supplementary video at 02:01-02:32).}
  \label{fig:quality_compare_user_sketch}
\end{figure*}

\section{Experiment and Results}

\subsection{Qualitative Analysis}

\paragraph{Comparison of motion field generation.} In this work, we choose to generate a colored representation of the motion field rather than generating the motion field directly. To validate this strategy, we trained a diffusion model that directly predicts the raw motion field. This is achieved by replacing the AutoencoderKL module in the diffusion model with a motion field Autoencoder. Figure \ref{fig:motion} showcases the colored representation of motion fields generated by our sketch-to-motion diffusion model. In contrast to raw motion field generation, the colored representations better preserve fine-grained motion information. We quantitatively validate this by computing the mean squared error (MSE), peak signal-to-noise ratio (PSNR), and learned perceptual image patch similarity (LPIPS) metrics between the generated colored representations, raw motion fields, and ground truth motion fields, as presented in Table \ref{tab:compare_motion}. This enhanced preservation of motion details improves the guidance quality for downstream temporal motion prediction and video generation.

\begin{table}[h]
\caption{Quantitative evaluation of colored representation and direct motion field generation.}
\centering
\begin{tabular}{cccc}
\hline
Method & MSE            & PSNR        & LPIPS     \\ \hline
Direct motion field    & 324.552          & 25.410          & 0.178   \\
Colored representation   & \textbf{248.118} & \textbf{26.800} & \textbf{0.157} \\ \hline
\end{tabular}
\label{tab:compare_motion}
\end{table}

\paragraph{Animating fluid elements with different motion sketches.} By providing different motion sketches, users can intuitively control the motion of fluid elements within the generated landscape videos. As shown in Figure \ref{fig:diff_sketches}, the ocean waves exhibit diverse dynamic behaviors under the guidance of different motion sketches, particularly in terms of flow direction and wave shape. It demonstrates the high responsiveness and expressive capacity of our method to sketch inputs.

\paragraph{Cross-paradigm comparison with trajectory-based controllable video generation methods.} We compare SketchFluid with three representative trajectory-based controllable image-to-video generation methods: Tora \cite{zhang2025tora}, SG-I2V \cite{namekata2024sgi2v}, and MOFA-Video \cite{niu2024mofa}. Tora and SG-I2V use sparse trajectories to guide video generation, while MOFA-Video further converts sparse controls into dense motion flows before image animation. These methods mainly rely on sparse trajectories or keypoint sequences to control the motion of objects, keypoints, or local target regions. In contrast, SketchFluid focuses on dense fluid motion control, where the input sketches describe spatially continuous flow directions and local motion variations over extended fluid regions. Therefore, this comparison is intended as a cross-paradigm evaluation rather than a strictly equivalent input-form comparison.

To adapt these baselines to our setting, we convert the input motion sketches into multiple trajectory curves and use the same reference images and text prompts for all methods. Although MOFA-Video performs sparse-to-dense motion adaptation internally, its manual control interface still relies on sparse trajectories or keypoint sequences, and thus it also requires the conversion from dense motion sketches to sparse trajectories in our experiments. In addition to sketches extracted from ground-truth motion fields, we further include hand-drawn motion sketches to evaluate whether the methods can follow user-specified fluid motion guidance at inference time. These user sketches are not generated from ground-truth motion fields and are used only as control inputs during inference, which helps evaluate the practical controllability of SketchFluid under non-GT sketch conditions. For our method, we evaluate two variants: Ours-Pre predicts temporal motion from the initial motion field, while Ours-Inter conditions on both initial and terminal motion fields. To ensure a fair comparison without introducing additional motion information, Ours-Inter reuses the generated initial motion field as the terminal condition.

The generated results are shown in Fig.~\ref{fig:quality_compare}. Trajectory-based methods can partially follow simple motion trends, but they often struggle to control dense and spatially continuous fluid dynamics. In the ``river'' example, SG-I2V generates motion in the bottom-right region that contradicts the input guidance, while Tora produces unnatural turbulence near the vortex region and inconsistent flow directions above it. In the ``waves'' example, SG-I2V loses effective control over the wave motion and produces largely static waves with noticeable viewpoint changes, while Tora introduces unnatural splash effects during the ebb-tide phase. MOFA-Video produces more stable motion than Tora and SG-I2V due to its sparse-to-dense motion adaptation, but it still cannot fully capture fine-grained dense fluid motion patterns. 
We further evaluate inference-time controllability using hand-drawn motion sketches, as shown in Fig.~\ref{fig:quality_compare_user_sketch}. For Tora, SG-I2V, and MOFA-Video, we convert the hand-drawn sketches into sparse trajectory curves following the same protocol.

We provide two representative examples: a waterfall descending from a mountain and waves crashing against rocks. In the waterfall example, SG-I2V misinterprets the input sketch as a viewpoint change rather than fluid motion guidance. Tora and MOFA-Video can generate downward waterfall motion to some extent, but they also distort the mountain structure and introduce unnatural deformation in the background region. In contrast, SketchFluid preserves the surrounding mountain structure while applying the falling motion to the waterfall region, producing more coherent and visually stable fluid dynamics. In the waves-crashing-against-rocks example, Tora tends to produce viewpoint changes rather than effectively animating the waves. SG-I2V fails to accurately apply the specified motion to the seawater around the rocks, while MOFA-Video causes the wave motion to spill over onto the rocks, resulting in unnatural rock movement. In contrast, SketchFluid better follows the motion directions and local variations specified by the input sketch, producing clearer and more continuous wave motion around the rocks while maintaining the structural stability of the scene.

These results suggest that sparse trajectory-based control remains limited for dense fluid motion generation, while SketchFluid better preserves spatially continuous motion guidance and generates more controllable fluid videos from a single image. More comparisons are provided in the supplementary video.

\begin{figure}[t]
  \includegraphics[width=\linewidth]{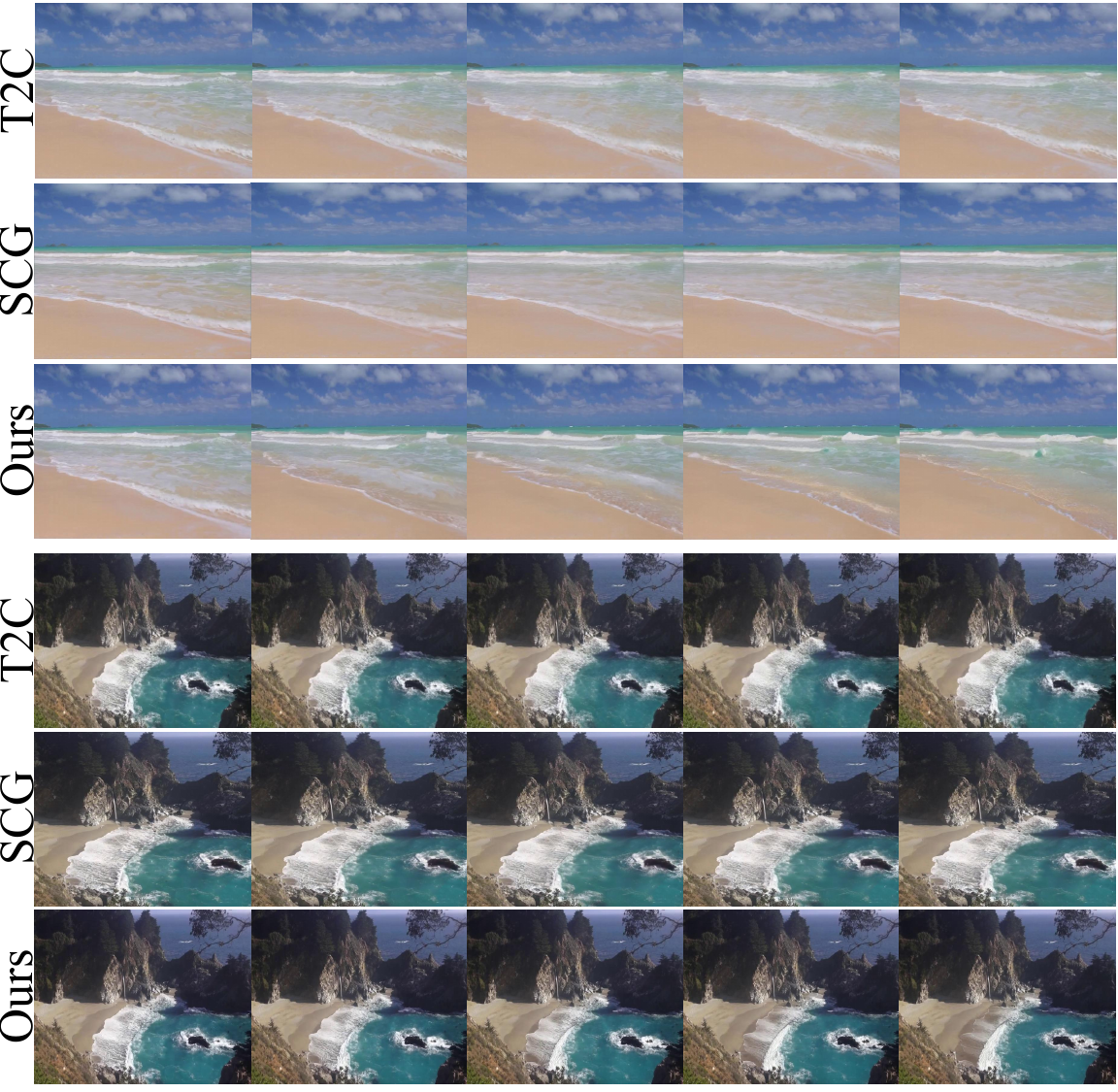}
  \caption{ Qualitative Comparison with T2C and SCG. Our method can generate fluid animations with significantly more intricate motion patterns. (In supplementary video 03:04-03:36).}
  \label{fig:compare_with_cinemagraph}
\end{figure}

\paragraph{Comparison with state-of-the-art cinemagraph generation methods.} We further compare our SketchFluid framework with Text2Cinemagraph (T2C) \cite{mahapatra2023text} and StyleCineGAN (SCG) \cite{choi2024stylecinegan}, which generate fluid animations by warping pixels within the fluid region using a single motion field. As shown in Figure \ref{fig:compare_with_cinemagraph}, our framework generates more complex and realistic fluid motions, capturing richer dynamic details and natural flow characteristics, and significantly surpasses the generated cinemagraphs in terms of visual realism.

\begin{figure*}[t]
  \includegraphics[width=\linewidth]{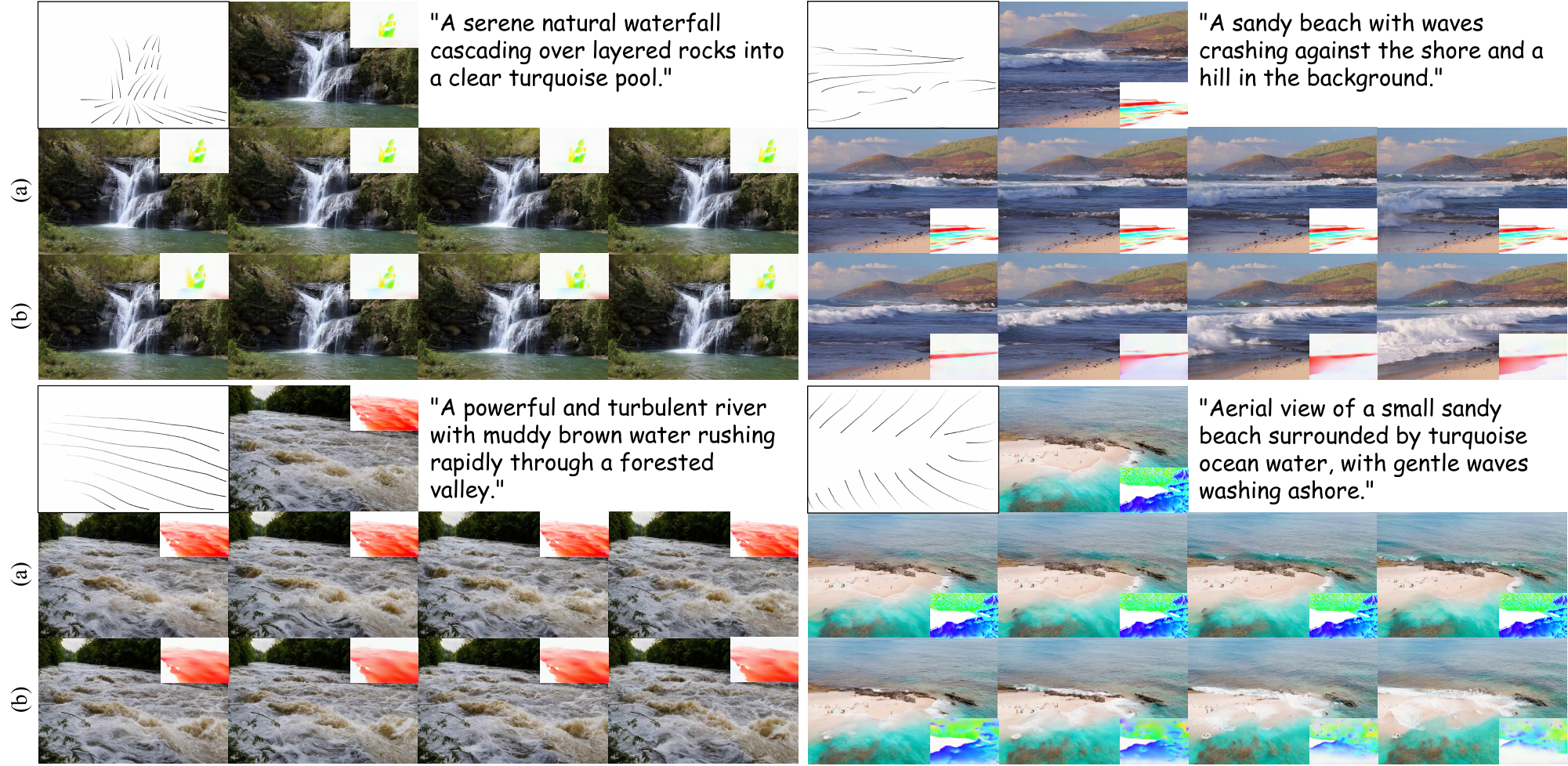}
  \caption{Ablation study on temporal motion prediction. Comparison between using (a) temporal motion sequence and (b) a single motion field as conditioning inputs. Conditioning on a temporal motion sequence produces fluid motions with more complex and richer fluid flow dynamics. (In supplementary video 03:36-04:40).}
  \label{fig:abulation_study}
\end{figure*}

\begin{table}[h]
\caption{Quantitative comparison of generated landscape videos against ground truth. Ours-Pre uses initial-motion conditioning, while Ours-Inter uses identical initial and terminal motion-field conditions.}
\centering
\begin{tabular}{cccc}
\hline
Method & FVD↓            & LPIPS↓        & CLIPSIM↑     \\ \hline
Tora    & 1873.771          & 0.327          & 0.959   \\
SG-I2V    & 1809.240          & 0.388          & 0.890    \\
MOFA & 1023.23    & 0.265   & 0.960   \\
Ours-Pre   & 742.801 & 0.168 & \textbf{0.977} \\ 
Ours-Inter   & \textbf{503.769} & \textbf{0.158} & 0.976 \\ \hline
\end{tabular}
\label{tab:compare}
\end{table}

\begin{table}[h]
\caption{Quantitative comparisons regarding the generated landscape cinemagraphs quality with ground truth, both driven by the same input motion field.}
\centering
\begin{tabular}{cccc}
\hline
Method & FVD↓            & LPIPS↓        & CLIPSIM↑     \\ \hline
SCG    & 1735.766          & 0.377          & 0.888    \\
T2C    & 1140.026         & 0.223          & 0.910    \\
Ours  & \textbf{667.910} & \textbf{0.153} & \textbf{0.976} \\ \hline
\end{tabular}

\label{tab:compare_cine}
\end{table}

\subsection{Quantitative Analysis}
To quantitatively evaluate the effectiveness of our approach, we compare the performance of our SketchFluid against Tora, SG-I2V, and MOFA-Video with Frechet Video Distance (FVD) \cite{unterthiner2018towards}, LPIPS \cite{zhang2018unreasonable} and CLIPSIM \cite{wu2021godiva}. The FVD serves to evaluate visual quality and temporal consistency, LPIPS to measure perceptual similarity, and CLIPSIM to assess semantic consistency between the generated and reference videos. We use the validation set from the landscape dataset \cite{holynski2021animating}. All videos are standardized to 49 frames with a resolution of $720 \times 480$ to ensure a fair comparison. As shown in Table \ref{tab:compare}, our method achieves the best performance across all metrics. This demonstrates that the landscape videos generated by our approach are more closely aligned with the ground truth compared to those produced by Tora, SG-I2V, and MOFA-Video. We further conducted a quantitative comparison with two state-of-the-art cinemagraph generation methods, T2C and SCG, to evaluate the advantages of our generated videos in terms of visual quality over traditional cinemagraphs. To ensure a fair comparison, all methods were provided with the same motion field as input. Table \ref{tab:compare_cine} shows that our SketchFluid achieved the highest scores across all evaluation metrics. The fluid quality of the videos generated by SketchFluid is significantly superior to that of existing cinemagraph methods.

\begin{table}[h]
\centering
\caption{Image-plane motion statistics comparison. Dense 2D motion fields are estimated from real and generated videos using VideoFlow. The distance metrics are computed against real landscape videos, where lower values indicate motion statistics closer to real videos. $\Delta$Vel., $\Delta$Div., $\Delta$Vort., and $\Delta$TempVar denote the distances to real-video statistics for velocity magnitude, divergence, vorticity, and temporal motion variation, respectively.}
\label{tab:motion_statistics}
\scalebox{0.90}{
\begin{tabular}{ccccc}
\toprule
Method &  $\Delta$Vel.$\downarrow$ & $\Delta$Div.$\downarrow$ & $\Delta$Vort.$\downarrow$ & $\Delta$TempVar$\downarrow$ \\
\midrule
Ours-Pre & 0.395214 & \underline{0.002255} & 0.006210 & \textbf{0.005413} \\
Ours-Inter & 0.320807 & \textbf{0.001451} & 0.005012 & \underline{0.015427} \\
MOFA & \underline{0.178642} & 0.002664 & \underline{0.004403} & 0.079875 \\
Tora & 2.362157 & 0.015333 & 0.019588 & 0.509568 \\
SG-I2V & 0.463332 & 0.003019 & 0.004810 & 0.115126 \\
T2C & 0.255928 & 0.004112 & 0.007099 & 0.104313 \\
SCG & \textbf{0.053036} & 0.002833 & \textbf{0.003288} & 0.112953 \\
\bottomrule
\end{tabular}
\label{tab:compare_statics}
}
\end{table}

To further evaluate the motion fidelity of generated fluid videos, we analyze the statistical properties of estimated image-plane motion fields. Since our framework is data-driven and does not impose explicit physical constraints, this analysis is intended as a practical motion-fidelity evaluation rather than a strict physical validation of 3D fluid dynamics. We estimate dense 2D motion fields from both real and generated videos using VideoFlow, after standardizing all videos to the same spatial resolution and frame number. Given an estimated motion field $\mathbf{u}(x,y)=(u(x,y),v(x,y))$, we compute four statistics: velocity magnitude, divergence, vorticity, and temporal motion variation. Velocity magnitude measures the overall motion intensity, divergence measures local expansion and contraction in the image-plane flow, vorticity describes local rotational motion structures, and temporal motion variation measures frame-to-frame motion-field changes, reflecting the temporal evolution of fluid motion. We denote the corresponding distance metrics as velocity magnitude distance ($\Delta$Vel.), divergence distance ($\Delta$Div.), vorticity distance ($\Delta$Vort.), and temporal motion variation distance ($\Delta$TempVar), respectively. For $\Delta$Vel., $\Delta$Div., and $\Delta$Vort., we compute the Wasserstein distance between each generated method and real videos. For $\Delta$TempVar, we compute the difference from real videos based on the mean frame-to-frame motion variation. Lower values indicate motion statistics closer to real videos.

As shown in Table~\ref{tab:compare_statics}, SketchFluid achieves the lowest $\Delta$TempVar among all generated methods, with a value of 0.0054. This indicates that the temporal evolution of our generated motion fields is closest to that of real landscape videos, supporting the effectiveness of the proposed temporal motion guidance. The proposed method also performs well in divergence-related statistics. Ours-Inter achieves the lowest $\Delta$Div. of 0.0015, while Ours-Pre achieves the second-lowest value of 0.0023, suggesting better local flow stability and fewer strong local motion distortions. Although some baselines obtain lower $\Delta$Vel. or $\Delta$Vort., such as SCG, they show much larger $\Delta$TempVar than our method. This suggests that matching static motion distributions alone does not necessarily lead to realistic temporal motion evolution. Overall, these results show that SketchFluid better captures image-plane temporal motion dynamics while maintaining stable local flow behavior. Since these statistics are computed from projected 2D optical flow, they should be interpreted as practical motion-fidelity analysis rather than strict physical validation.

\subsection{Ablation Study}
We analyze the effect of temporal motion prediction on final video generation performance. Specifically, we evaluate the motion-guided video generation model by replacing the temporal motion sequence with a single motion field. As shown in Figure \ref{fig:abulation_study}, employing a temporal motion sequence leads to more intricate and controllable fluid dynamics in the generated video compared to using a single motion field. This comparison highlights the superiority of our temporal motion prediction network in capturing dynamic fluid behavior over time.

\begin{table}[h]
\caption{Ablation study on temporal motion prediction.}
\scalebox{0.88}{
\begin{tabular}{c|c|c|c|c}
\hline
Methods                               & Categories                     & MCS↑   & TFE↑      & DSE↓    \\ \hline
\multirow{3}{*}{Single motion}   & \multicolumn{1}{c|}{waterfall} & 4.264 & 2720.963 & 0.6604 \\ \cline{2-5} 
                                      & river                          & 6.780 & 5208.291 & 0.604  \\ \cline{2-5} 
                                      & sea                            & 4.141 & 2371.882 & 0.688  \\ \hline
\multirow{3}{*}{Temporal motion} & waterfall              & \textbf{4.402} & \textbf{2856.412} & \textbf{0.65}   \\ \cline{2-5} 
                                      & \multicolumn{1}{c|}{river}     & \textbf{7.068} & \textbf{5609.247} & \textbf{0.597}  \\ \cline{2-5} 
                                      & \multicolumn{1}{c|}{sea}       & \textbf{5.692} & \textbf{4683.319} & \textbf{0.633}  \\ \hline
\end{tabular}
}
\label{tab:ablation_study}
\end{table}

\begin{figure*}[t]
\centering
  \includegraphics[width=\linewidth]{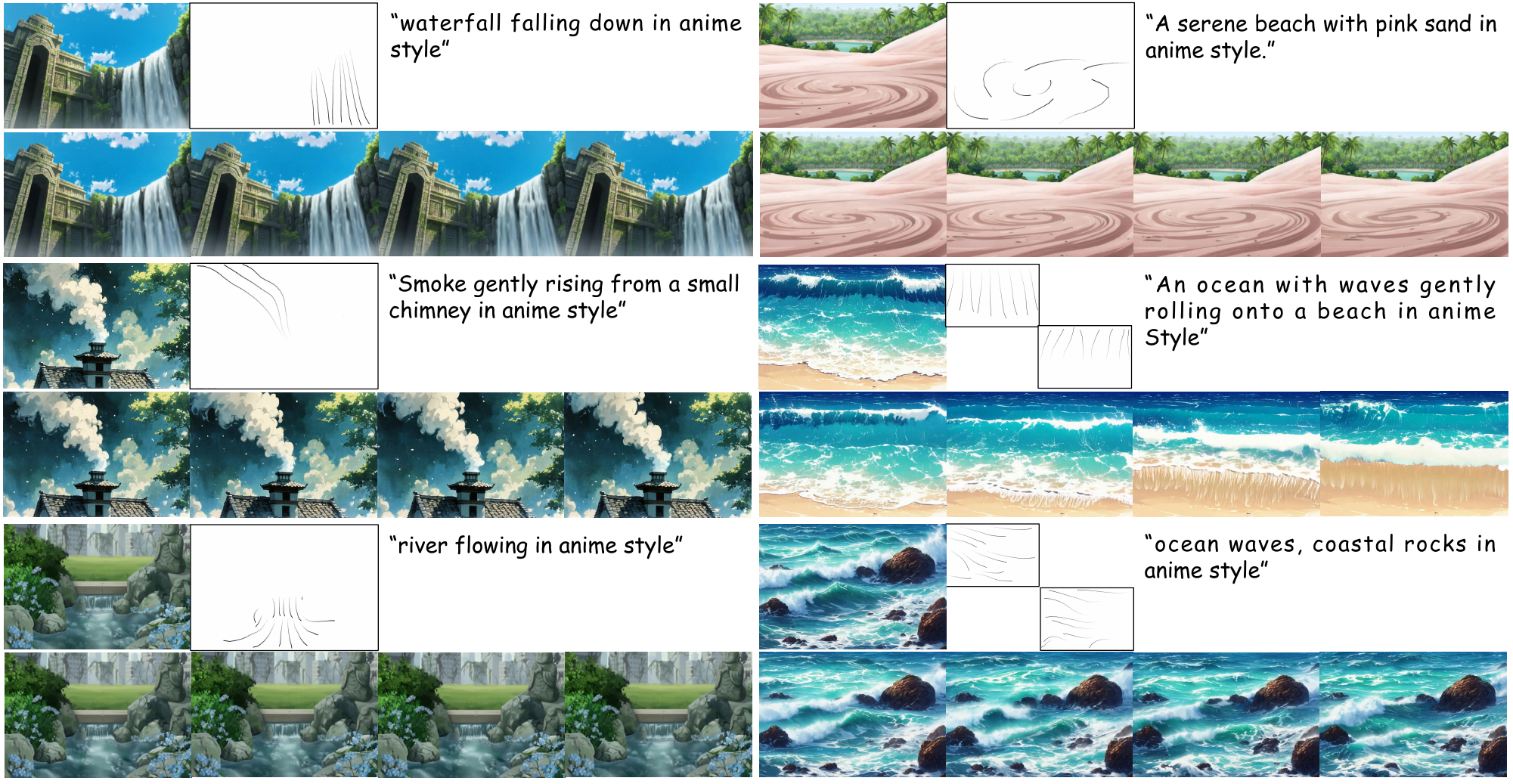}
  \caption{Sketch-guided anime fluid motion generation in static image using hand-drawn sketches and prompts (from left to right, top row of each example). (In supplementary video 04:40-05:12). }
  \label{fig:anime}
\end{figure*}

To quantitatively evaluate the motion complexity of the generated fluid videos, we employ three complementary temporal metrics: Mean Consecutive Difference (MCS) \cite{bobick2001representation}, Temporal Frequency Energy (TFE) \cite{watson1987cortex}, and Dynamic SVD Energy (DSE) \cite{schmid2010dynamic}. As shown in Table \ref{tab:ablation_study}, videos generated with a temporal motion sequence as the conditioning input achieve notable improvements across all three metrics. Specifically, the MCS increases significantly, indicating larger pixel-wise differences between consecutive frames and therefore higher overall motion intensity—reflecting more active and vivid fluid dynamics. Meanwhile, the rise in TFE suggests stronger high-frequency temporal components in the frame-difference spectrum, capturing quicker and more abrupt variations in motion. In contrast, the DSE decreases markedly, implying that the temporal variation cannot be represented by a single dominant singular mode, which corresponds to richer and more diverse dynamic structures in the generated sequences. These results demonstrate that temporal conditioning substantially enhances both the diversity and realism of fluid motion. This effect is particularly evident in the sea-wave example, where the temporally guided generation produces more coherent, continuous, and physically plausible wave dynamics compared to those generated from a single motion field.

\begin{table}[h]
\caption{User preference study of generated landscape videos assessing overall visual and motion qualities.}
\centering
\begin{tabular}{ccc}
\hline
Methods & Visual Quality & Motion Quality \\ \hline
Tora & 5.510 $\pm$ 2.529  & 5.927 \( \pm \) 2.292 \\
SG-I2V & 6.344 $\pm$ 2.020  & 6.208 \( \pm \) 2.076  \\
MOFA & 6.448 $\pm$ 1.892  & 6.271 \( \pm \) 2.074  \\
SCG & 6.615 $\pm$ 1.642  & 6.031 \( \pm \) 2.043 \\
T2C & 6.375 $\pm$ 1.916  & 5.688 \( \pm \) 2.351 \\
Ours & \textbf{8.339 $\pm$ 1.427}  & \textbf{8.396 \( \pm \) 1.517} \\
\hline
\end{tabular}
\label{tab:user_study_1}
\end{table}

\subsection{User Study}
We conducted a user study involving 32 participants to assess the performance of our method in comparison with the previously mentioned video and cinemagraph generation approaches. Participants were presented with the generated videos alongside their input motion sketches and asked to rate the visual and motion quality using a 10-point Likert scale (1 = very poor, 10 = excellent). Specifically, visual quality refers to the aesthetic appeal of the videos, while motion quality evaluates the naturalness and continuity of fluid motion, as well as its consistency with the flow directions and motion patterns specified by the input sketches. Table \ref{tab:user_study_1} presents the statistical results of the user study. Our method achieves higher scores in both visual and motion quality, suggesting that the fluid motions better follow the input sketches while maintaining higher perceptual quality.

\subsection{Stylized Video Generation}
By leveraging the generalization and style transfer capabilities of diffusion models, our framework can extend beyond the training domain and support stylized images as reference inputs. Fig. \ref{fig:anime} presents examples of anime-style fluid animations using SketchFluid. The results show SketchFluid can generate smooth and coherent animations that not only preserve realistic motion dynamics but also faithfully retain the visual style of anime.

\begin{figure}[t]
\centering
  \includegraphics[width=\linewidth]{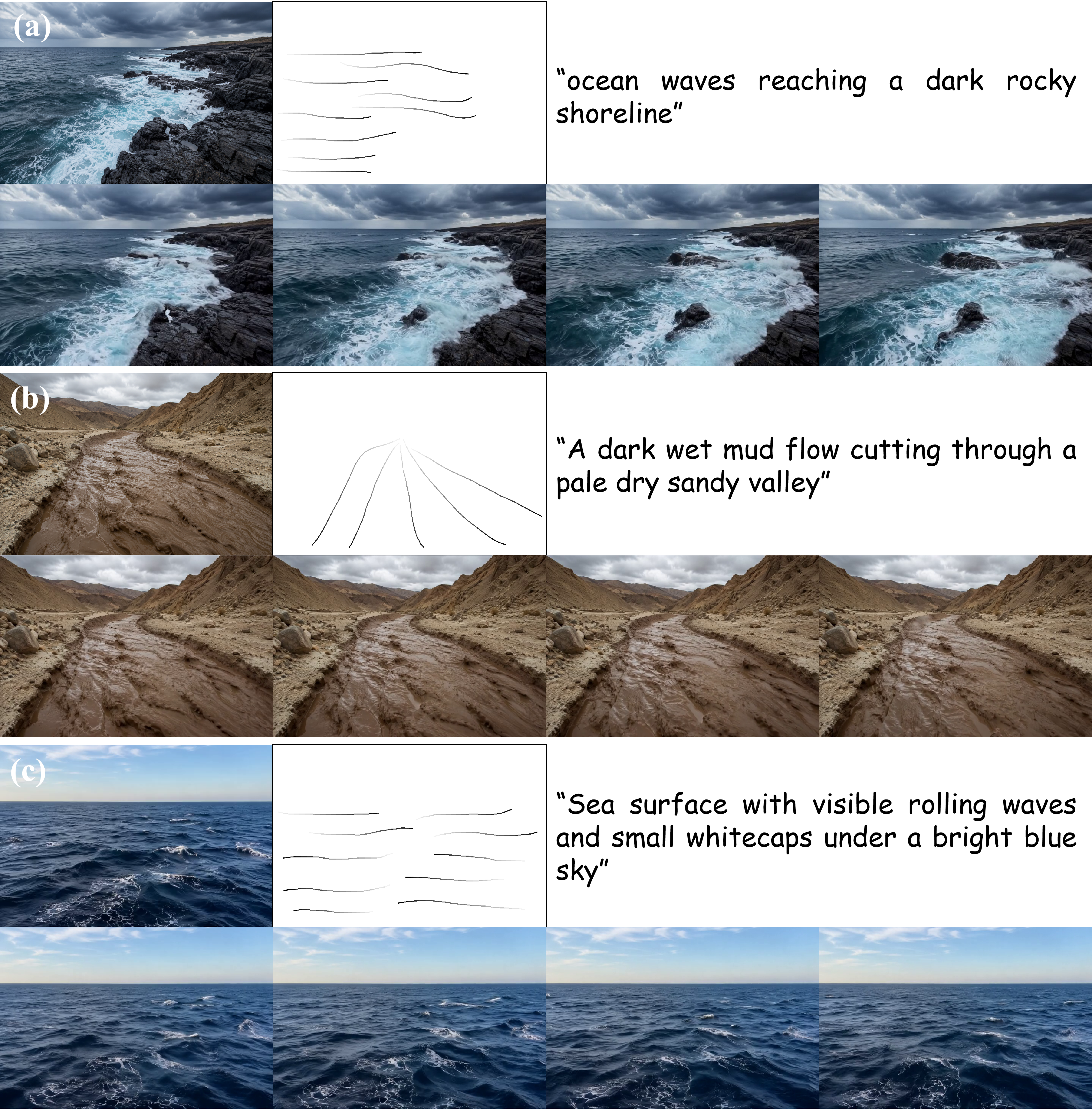}
  \caption{Failure cases of our method. (a) Boundary artifacts near complex shorelines, rocks, or mask edges, where water and foam motion may become unstable around solid regions. (b) Limited generalization to out-of-distribution fluid types such as mud flow, where the generated motion may appear water-like or mechanically translated. (c) Reduced robustness to inconsistent or physically implausible motion sketches, where opposite sketch directions can lead to locally incoherent motion. (In supplementary video 05:12-05:40).}
  \label{fig:failure_cases}
\end{figure}

\section{Limitations}

Although our method can generate visually plausible fluid motion from user-provided sketches, it still has several limitations. First, Fig.~\ref{fig:failure_cases}(a) shows that our method may produce boundary artifacts near complex shorelines, rocks, or mask edges. Although the overall wave motion is reasonable, the water and foam around rocks can become unstable because fluid--solid interactions are not explicitly modeled. Then, Fig.~\ref{fig:failure_cases}(b) illustrates limited generalization to out-of-distribution fluid types. For mud flow, the generated motion may appear water-like or mechanically translated, rather than exhibiting material-specific dynamics such as high viscosity, slow deformation, and local accumulation. Finally, Fig.~\ref{fig:failure_cases}(c) shows that inconsistent or opposite sketch directions can lead to locally incoherent motion, indicating limited robustness to physically implausible sketch inputs. These limitations suggest future directions such as boundary-aware motion modeling, material-specific fluid control, and sketch validation or refinement mechanisms.

\section{Conclusions}
This paper introduced SketchFluid, a novel framework that facilitates controllable fluid animation in landscape video synthesis from static images. By leveraging sketch-based guidance using motion sketches, the proposed framework enables controllable specification of flow directions and motion patterns for diverse fluid phenomena, including rivers, ocean waves, waterfalls, and smoke, thereby enhancing both realism and user interactivity in generative visual content. We evaluated SketchFluid through comprehensive quantitative and qualitative comparisons with state-of-the-art trajectory-based video generation methods and cinemagraph generation methods. The results show that SketchFluid consistently outperformed all baselines in controlling fluid motions in the generated videos. At inference time, SketchFluid requires approximately 12 minutes to generate the fluid video using one NVIDIA H100 GPU due to the utilization of three distinct diffusion models. We plan to explore acceleration strategies or model compression techniques to improve efficiency as future work. 

\appendix

\section*{Appendix: Motion field visualization}
\begin{figure}[t]
\centering
  \includegraphics[width=0.5\linewidth]{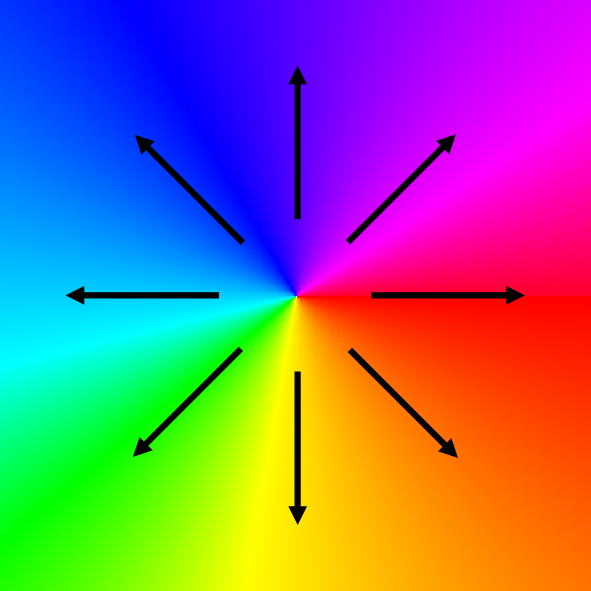}
  \caption{Color wheel of motion field visualization.}
  \label{fig:color_wheel}
\end{figure}

This paper adopts the motion field visualization method proposed by Baker et al.~\cite{baker2011database} to generate a color-coded representation of motion fields. The corresponding color wheel is shown in Fig.~\ref{fig:color_wheel}. In this visualization, the hue of each color encodes the direction of the corresponding motion vector, while the saturation indicates its magnitude. This method provides an intuitive representation of motion patterns, allowing the direction and magnitude of motion at each spatial location to be directly inferred from the color characteristics.

\subsection*{Acknowledgements}
This paper is based on results obtained through GENIAC (Generative AI Accelerator Challenge), an initiative aimed at strengthening Japan’s generative AI development capabilities and implemented by the Ministry of Economy, Trade and Industry (METI) and the New Energy and Industrial Technology Development Organization (NEDO). This work was supported from JSPS KAKENHI (Grant No. 25K00154) and the Japan Science and Technology Agency (JST) (Project No. JPMJBY24D6).

\subsection*{Electronic Supplementary Material}
Supplementary material (including the generated fluid videos, qualitative results of comparative experiments, and ablation studies) is available in \url{https://www.dropbox.com/scl/fi/jsyin3ekvxydn09r43lmr/sketchfluid_demo.mp4?rlkey=c8zspv1q0aof5y0itwgyl12f7&st=ih9wlqwa&dl=0}.

{
    \small
    \bibliographystyle{ieeenat_fullname}
    \bibliography{main}
}


\end{document}